\documentclass{article}
\usepackage[export]{adjustbox}
\usepackage{spconf,amssymb,amsmath,graphicx,booktabs}
\usepackage{multirow}
\usepackage{makecell}
\usepackage{url}
\usepackage{hyperref}
\usepackage{mathtools}
\usepackage{bm}
\usepackage{float}
\newcommand{\tabincell}[2]{\begin{tabular}{@{}#1@{}}#2\end{tabular}}
\title{AN END-TO-END SPEECH ACCENT RECOGNITION METHOD based on HYBRID CTC/ATTENTION TRANSFORMER ASR}
\name{Qiang Gao, Haiwei Wu, Yanqing Sun, Yitao Duan}
\address{NetEase Youdao, Beijing, China %\\
}
\begin{document}
%\ninept
%
\maketitle

\begin{abstract}
This paper proposes a novel accent recognition system in the framework of a transformer-based end-to-end speech recognition system. To incorporate the pronunciation and linguistic knowledge into the network, we first pre-train an ASR model in a hybrid CTC/attention manner. Then, focusing on accent recognition, we extend the output token list by inserting accent labels to the transcripts and finetune the network parameters with an accented speech dataset. Our work is evaluated on the Interspeech 2020 Accented English Speech Recognition Challenge. Experiments show that our method achieves an accuracy of 72.39\% on the test set and 80.98\% on the development set, outperforming the baseline system by a very large margin. Our submitted system ranked second in the accent recognition task in the challenge.
\end{abstract}

\section{Introduction}
\label{sec:intro}

With the rapid development of neural network technologies, the state-of-the-art performance of automatic speech recognition (ASR) systems are now close to or even better than the human-level. While in real-life scenarios, it is degraded severely due to the accents of non-native speakers \cite{Weninger2019}. It is believed that the knowledge of accents could help enhance the robustness of the ASR system, which reveals the significance of accent recognition \cite{Weninger2019, Jain2019}. Besides, identifying the speakers' accents can also be applied in many areas such as voice assistants, targeted advertising, and multi-national trade. As a result, the field of accent/dialect recognition is attracting more and more attention recently. In this year, the Interspeech 2020 Accented English Speech Recognition Challenge (AESRC) \cite{data} is held focusing on the solutions of accent recognition as well as speech recognition with accents. In our paper, we describe our submitted system and proposed method in accent recognition.

Generally, the system of accent recognition comprises two main components: feature extraction and modeling. From the perspective of features, researchers focus on the acoustic (spectral and/or prosodic), and phoneme discriminant features \cite{M2013Accent}. The acoustic features include mel-frequency cepstral coefficients (MFCC), log mel-filterbank energies (Fbank), and shifted delta coefficients (SDC) features, which are commonly utilized in other speech areas. The phoneme discriminant features usually include bottleneck features and phoneme posterior probability (PPP) features \cite{li2016generalized}, which are extracted from a pre-trained phoneme recognizer.

From the view of modeling methods, one traditional approach involves modeling speech data with the Gaussian mixture model (GMM) mean supervectors \cite{M2013Accent, biadsy2011dialect}, which is then followed by a classifier such as support vector machine (SVM) and logistic regression (LR). Another approach employs joint factor analysis to compress the high-dimensional GMM mean supervectors and propose the i-vector \cite{M2013Accent, ramoji2020supervised}, which is an utterance-level representation successfully applied in speaker recognition and spoken language identification. With the increasing attention of neural network algorithms, researchers start to develop accent recognition systems in an end-to-end manner. \cite{wu2018audio} proposed a Convolutional Neural Network (CNN) with an attention mechanism to extract distinct features from each frequency band, which improves the recognition performance. \cite{ai2020new} implements a Time-delayed Neural network (TDNN) and 1D-CNN structure for accent recognition and achieves promising results.

In recent years, pre-training techniques have made a great impact on many areas, including speech recognition and spoken attribute recognition. Some researchers also find that training accent/language identification system with ASR knowledge in multi-task learning or pre-training is an effective scheme to improve recognition performance \cite{data}. In the baseline of AESRC2020, a transformer-based system is proposed for accent recognition, and ASR initialization manages to enhance recognition accuracy significantly.  

The work of \cite{Watanabe2017, Watanabe2018} jointly learns language and content information through extending the token list with language labels and achieve promising results. Inspired by this idea, we implement an accent recognition system with an extended token list combining transcripts and accent labels. Specifically, we first pre-train an end-to-end transformer-based speech recognition system, which is an encoder-decoder structure. Different from the baseline system, we maintain the decoder structure in the finetune process. Then, we introduce the accent labels into the target token list and tune the network parameters in the manner of end-to-end ASR training.

% This rest of the paper is organized as follows. Section 2 describes the background and the baseline system of AESRC2020, and in section 3, the structure of the transformer-based ASR system and our proposed system are introduced. Section 4 discusses the experimental results, and section 5 concludes our work, respectively.
\vspace{-0.1cm}

\section{The baseline system of AESRC2020}
\label{sec:baseline}

AESRC2020 \cite{data} has two tracks, track one for accent recognition and track two for accented speech recognition. In track one, the organizers provide an English speech dataset recorded by speakers from eight countries for training and evaluation, including America, Britain, China, India, Japan, Korea, Portugal, and Russia. Track two shares the same training data with track one, while its evaluation set contains two more unseen accents (Canadian and Spanish).

% See Table 1 for more details about the number and speaker of the dataset. It is worth mentioning that the number of speakers in the test set is much larger than the training and development set, which imposes a great challenge on the task.

The baseline system\footnote{https://github.com/R1ckShi/AESRC2020} proposes a network constructed with a multi-layer transformer structure, a statistical pooling layer, and a final fully-connected (FC) layer to identify different accents \cite{data}. The number of transformer encoding layer is set to three, six, and twelve for comparison, respectively. The statistical pooling layer calculates the mean and standard deviation of the transformer encoder output, which can be viewed as the utterance-level representation and fed into the final FC layer for classification. Based on this structure, the system with ASR-initialization is implemented and achieves significant improvement dramatically. In this approach, the transformer encoder is first initialized with the end-to-end ASR network trained with joint CTC/Attention loss and transferred to the task of accent recognition. Then the network is optimized with cross-entropy loss in the traditional classification pipeline.

% \begin{table}
%      \centering
%      % \begin{tabular}{@{}lcccc@{}}
%      \vspace{-0.2cm}
%      \caption{Dataset statistic (num / spk)}
%      \vspace{0.1cm}
%      \begin{adjustbox}{max width=0.99 \columnwidth}
%          \begin{tabular}{c c c c c}
%              \toprule
%              Accent & Train & Devel & Test \\ \midrule
%              RU	& 14945 / 37 & 1616 / 4 & 1709 / 318  \\
%              KR	& 16194 / 42 & 1458 / 4 & 1810 / 354  \\
%              US	& 16885 / 64 & 1426 / 6 & 2200 / 384  \\
%              PT	& 16343 / 48 & 1616 / 5 & 1819 / 231  \\
%              JPN & 15297 / 42& 1488 / 4 & 1794 / 344  \\
%              UK	& 17942 / 84 & 1581 / 8 & 1567 / 200  \\
%              CHN & 13583 / 46  & 1490 / 4 & 1863 / 215   \\
%              IND & 13351 / 38 & 1313 / 4 & 1731 / 481  \\
%              ES & -- & - & 1815 / 321   \\
%              CAN & -- & - & 1886 / 359   \\
%              \bottomrule
%          \end{tabular}
%      \end{adjustbox}
%     \vspace{-0.5cm}
%      \label{tab_snr}
%     %  \vspace{-0.5cm}
%  \end{table}

\section{Proposed method for speech accent recognition}
\label{sec:pagestyle}

In this section, we introduce our proposed method of speech accent recognition, which is built upon a transformer-based end-to-end ASR system.

\subsection{Transformer based ASR architecture}
\label{ssec:subhead}

The end-to-end ASR architecture in our work is a transformer-based hybrid CTC/attention architecture \cite{Tansformer, kim2017joint}, which is illustrated in Fig. 1. The encoder and decoder are composed of a stack of {\it{N}} and {\it{M}} transformer blocks respectively, each of which consists of a self-attention network and a position-wise feed-forward network. 
 
\begin{figure}[th]
    % \vspace*{-0.3cm}
    \centering
    \includegraphics[width=7cm]{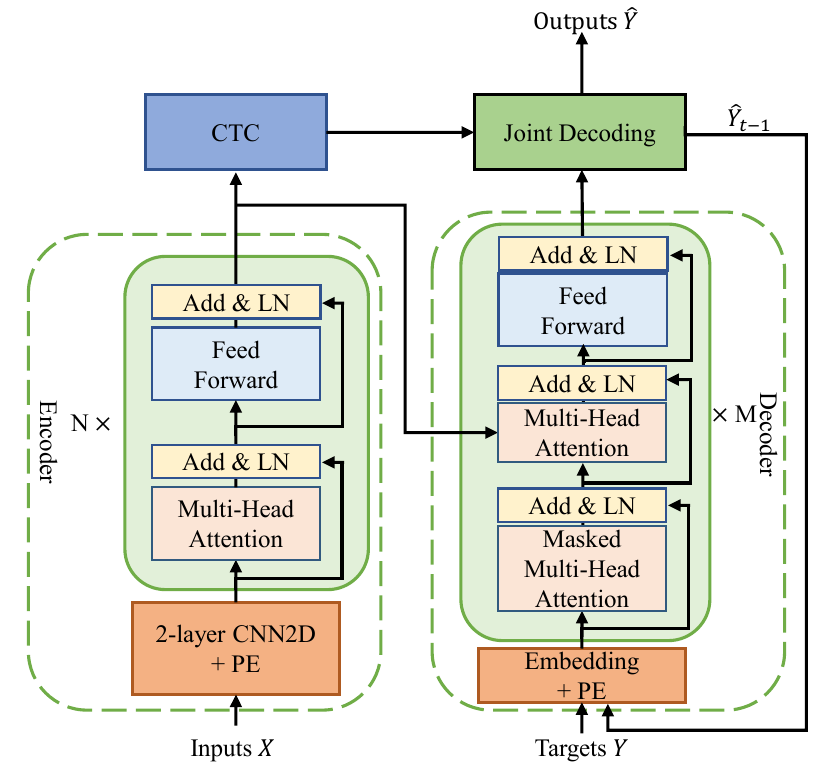}
    \caption{The transformer model with hybrid CTC/attention architecture. LN and PE refer to layer normalization and positional embedding.}
    \label{ch3_mtl_cnn}
    % \vspace*{-0.3cm}
\end{figure}

The self-attention network can be formulated as:

\begin{equation}
  \textrm{SA}(Q, K, V) = \textrm{softmax}(\frac{QK^T}{\sqrt{d_k}})V \label{XX},
\end{equation}
where {\it{Q, K, Y}} are the inputs for the attention layer, which are considered to be a query and a set of key-value pairs, respectively. $d_k$ denotes the dimension of {\it{K}}. The attention weights are computed by the dot products of the query with all keys and the division by $\sqrt{d_k}$, following a softmax function for normalization.

Multi-head attention ($\textrm{MHA}$) is composed of several self-attention layers running in parallel:
\begin{equation}
 \begin{aligned}
  \textrm{MHA}(Q, K, V) =  \textrm{Cat}(H_1, H_2, ..., H_h)W^o,\\
  H_i = \textrm{SA}(Q_i, K_i, V_i), i = 1, 2, ..., h,
 \end{aligned}
 \label{XX}
\end{equation}
where {\it{Q, K, Y}} are the same with SA, $W^o$ is a learnable weight matrices, and $h$ is the number of attention heads in this layer. {\it{$H_i$}} is the output of the $i$-th ($i = 1, 2, ..., h$) attention layer. Multi-head attention allows the model to learn richer features from different representation subspaces at different positions.

Position-wise feed-forward networks (PFFN) is a module consisting of two linear transformations followed by a ReLU activation function. In this paper, we replace ReLU with GeLU activation \cite{2016gelu}, which has been widely used in BERT \cite{2018bert} and achieves promising results.

% \begin{equation}
%   \textrm{PFFN}(x) =  \textrm{GeLU}(xW_1+b_1)W_2+b_2 \label{XX}.
% \end{equation}

Hybrid CTC/attention end-to-end ASR architecture has the ability to utilize both advantages effectively. Fig.1 illustrates that the same transformer structure is shared with CTC (connectionist temporal classification) \cite{GravesFGS2006ctc} and attention encoder networks. During training, the CTC objective function is introduced as an auxiliary task. The loss function is defined by:
\begin{equation}
  Loss = \alpha  \, loss_{\mathrm{ctc}} + (1 - \alpha)  \, loss_{\textrm{att}}, 0 \leq \alpha \leq 1,
 \label{XX}
 \vspace*{-0.1cm}
\end{equation}
where {\it{$\alpha$}} is a tunable parameter, {\it{$loss_{\mathrm{att}}$}} and {\it{$loss_{\mathrm{ctc}}$}} are loss functions from the decoder and CTC. {\it{$\alpha$}} is set to 0.3 in our experiments. Label smoothing \cite{szegedy2015rethinking} is also applied to prevent the network from becoming over-confident while training. We set the weight of label smoothing to 0.1.

During decoding, our end-to-end speech recognition system combines the CTC and attention-based sequence probabilities in beam search process \cite{hori-etal-2017-joint}. The CTC probabilities do not allow large jump or looping of the same frames. Thus, it could help the attention mechanism choose a hypothesis with better alignment and exclude irrelevant hypotheses. The process can be formulated by:
\begin{small}
\begin{equation}
 \begin{aligned}
  \hat{Y} =  \mathop{\textrm{argmax}}\limits_{Y\in \mathcal{Y}^{*}} \{\lambda  \, \textrm{log}  \, P_{\textrm{ctc}}(Y|X) + (1 - \lambda)  \, \textrm{log}  \, P_{\textrm{att}}(Y|X)\}, \\
  0 \leq \lambda \leq 1,
 \end{aligned}
 \label{XX}
\end{equation}
\end{small}where {$P_{\textrm{ctc}}(Y|X)$} and {$P_{\textrm{att}}(Y|X)$} are the probabilities of the hypothesis {\it{Y}}. {$\mathcal{Y}^{*}$} refers to a set hypotheses of the target sequence. {$\lambda$} is set to 0.3 in the inference stage. 

\subsection{ASR-based speech accent recognition}
\label{ssec:subhead}

\begin{figure}[th]
    \centering
    \includegraphics[width=8.5cm]{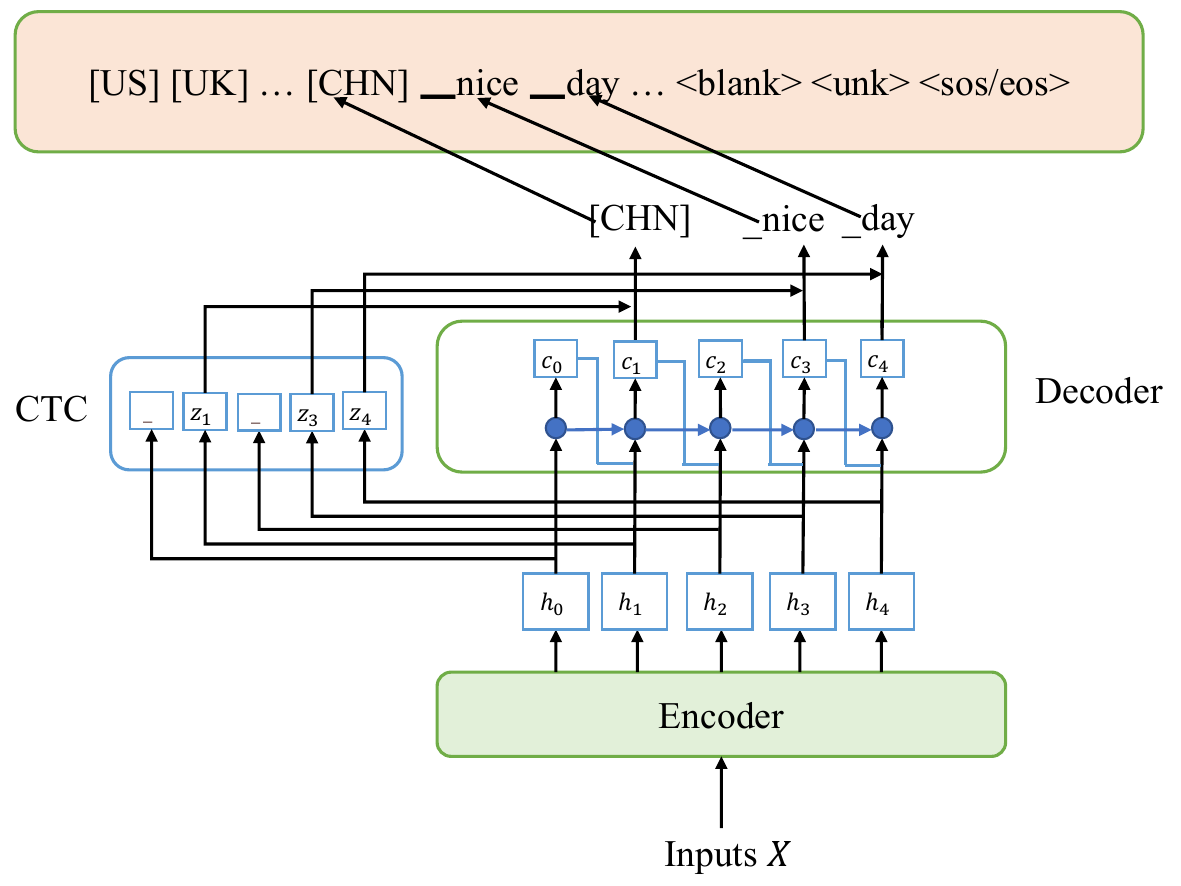}
    \vspace*{-0.3cm}
    \caption{ASR based speech accent recognition architecture. {$\it{h_*}$}, {$\it{z_*}$} and {$\it{c_*}$} are the encoder states, the CTC outputs and the decoder module's outputs, respectively.}
    \label{ch3_mtl_cnn}
    % \vspace*{-0.5cm}
\end{figure}

Speech accent is strongly dependent on speech content information, which can be implicitly learned by an ASR model. Therefore, we consider improving the performance of speech accent recognition by combining ASR.

Our training strategy has two main stages. In the first stage, we train a basic ASR model from scratch targeted with Byte-Pair Encoding (BPE) \cite{SennrichHB15bpe}. The BPE is generated from transcripts of the training data. After training the ASR model, in the second step, we transfer the task of the network from ASR to accent recognition. In specific, we insert accent labels in front of the transcripts of their corresponding utterances. With these new transcripts, we regenerate the BPE list and finetune the parameters of the ASR model. The process can be formulated as:
\begin{equation}
\begin{split}
&TokensList_1 = \textrm{BPE}(\{y_1, y_2, y_3, ..., y_n\}), \\
&TokensList_2 = \textrm{BPE}(\{y_1', y_2', y_3', ..., y_n'\}), \\
&y_n' = \mathrm{Cat}(accent, y_n), \\
&accent \in \{\textrm{[CHN]}, \textrm{[US]}, \textrm{[UK]}, \cdots \}, \\
\end{split}
\label{AA}
\end{equation}
where $y_n$ refers to the $n$-th transcript in the first stage and $y_n'$ denotes the $n$-th transcript in the second stage.

We employ the standard hybrid CTC/attention end-to-end ASR training process for training and decoding for both stages. In the inference period, We determine the accent of an utterance with the first output token.

Our proposed method has several advantages. First, our model learns the accent information and the content of the recordings simultaneously, so it has a better representation ability than the traditional classification methods. Besides, the approach can be easily implemented by inserting accent labels in front of the transcripts and regenerate the token list.

\section{EXPERIMENTS}
In this section, we describe the data preparation, experimental setup, and results in detail.

\subsection{Data preparation}
\label{ssec:subhead}

According to the competition rules, we are allowed to use the Librispeech dataset (about 960h) \cite{librispeech} and the competition dataset (about 160h) provided by AESRC2020. The training set is recorded from 401 speakers, and the development set and test set are recorded from 39 speakers and 3207 speakers, respectively. It is worth mentioning that the number of speakers in the test set is much larger than the training and development set, which imposes a great challenge on the task.
 
 Librispeech dataset has only transcripts, and the competition data has transcripts and corresponding accent tags. We adopt speed perturbation with factor 0.9, 1.0, and 1.1 to augment the training data. Besides, in order to enhance the robustness of the model, we use SpecAugment \cite{Park_2019_SpecAugment} (without time warp) for the input features during training. The input features have 83 dimensions, including 80-dimensional filter banks and 3-dimensional pitches. The features are computed with a 25 ms window and a 10 ms frame shift.
%  (pitch, delta-pitch, and Normalized Cross-Correlation Functions)

\begin{table}[!h]
     \centering
     % \begin{tabular}{@{}lcccc@{}}
     \caption{Accuracy (\%) of our method and baseline system on development set and test set of track one.}
     \vspace{0.2cm}
     \begin{adjustbox}{max width=0.99 \columnwidth}
         \begin{tabular}{c c c c c c}
             \toprule
             & Exp. & Method & Devel & Test \\ \midrule
             & E1 & ResNet & 55.9 & 36.2   \\
             & E2 & Transformer-12L \cite{data} & 47.8 & 33   \\
             & E3 & E2 + ASR-init \cite{data} & 76.1 & 64.9   \\
             & E4 & \textbf{Our method-1}  & \textbf{80.98} & \textbf{72.39}   \\
             & E5 & Our method-2 & 80.8 & 72.37   \\
             \bottomrule
         \end{tabular}
     \end{adjustbox}
    % \vspace{-0.5cm}
     \label{tab_snr}
    % \vspace{-0.5cm}
 \end{table}
 
 \begin{table*}[!h]
     \centering
     % \begin{tabular}{@{}lcccc@{}}
     \caption{Accuracy (\%) of each category in system E3 and E4 on test set of track one.}
     \vspace{0.2cm}
     \begin{adjustbox}{max width=2 \columnwidth}
         \begin{tabular}{ccccccccccc}
             \toprule
             & Exp. & Method & CHN & IND & JPN & US & UK & RU & PT & KR \\ \midrule
             & E3 & E2 + ASR-init \cite{data}	 & 57.4 & 88.4 & 62.4 & 40.2 & 89.4 & 63.8 & 63.6 & 53.8  \\
             & E4 & \textbf{Our method-1}  & \textbf{60.7} & \textbf{90.4} & \textbf{68.7} & \textbf{52.6} & \textbf{93.1} & \textbf{65.8} & \textbf{76.5} & \textbf{79.1}   \\
             \bottomrule
         \end{tabular}
     \end{adjustbox}
    % \vspace{-0.5cm}
     \label{tab_snr}
    %  \vspace{-0.5cm}
 \end{table*}

% \subsection{Model hyper parameters}
\subsection{Experimental setup}
\label{ssec:subhead}

We built our models using the ESPnet toolkit \cite{watanabe2018espnet}. A two-layer CNN structure is used as the downsampling module, and each of the layers has 512 filters with 3$\times$3 kernel size and 2$\times$2 stride. The length of the input sequence can be reduced to 1/4 after forwarding the front-end downsampling module. The encoder module has twelve transformer blocks, and the decoder module has six transformer blocks, respectively. In the multi-head attention networks, the head number is eight, and the dimension of the query, key, and value is 512. In the position-wise feed-forward networks, the inner dimension is 2048. We choose Adam optimizer with a warmup learning rate schedule (25000 warm steps) to train our model. For the output, the size of the vocabulary set is 5000, which includes 4989 English BPE characters, eight speech accent tags, blank, unknown-character, and SOS/EOS. In the inference stage, the beam size is set to 10.

Our accent recognition system has two stages. The first stage trains a basic ASR model from scratch using the Librispeech dataset and competition dataset (without accent labels for this stage) under the premise that the initial learning rate is 0.00395. The token list of this stage is $\it{TokensList_1}$. This stage needs 60 epochs of training. In the second stage, we replace the $\it{TokensList_1}$ with $\it{TokensList_2}$, which is expanded with accent tags. Then, we finetune the best model of the first stage with the competition data, whose transcripts include accent labels. This stage trains for 40 epochs with an initial learning rate of 0.000395. Finally, we use the model with the best accuracy in the second stage to obtain the test set result.

% In this system, we extract filter-bank energies from audio as the input. 

% In our experiments, we consider three systems. The first one is a ResNet-based audio classification system, implemented following the work in \cite{wu2019dku}. The ResNet system is composed of three structures. The front-end CNN structure captures the high-level abstract patterns from local feature descriptors. Then, the global average pooling structure transforms the local feature maps into a fixed-dimensional utterance-level representation. Finally, a two fully-connected layer structure is used to classify the accents. Cross-entropy loss is used as the loss function. More details about this system can be found in \cite{wu2019dku}. The second and the third one are transformer-based systems, which is provided by organizers and described in session 2.

In our experiments, we consider three basline systems. The first one is a ResNet-based audio classification system, implemented following the work in \cite{wu2019dku}. The ResNet system is composed of a front-end deep CNN structure, a global average pooling, and a two-layer FC structure. Cross-entropy loss is used as the loss function in this system. The second and the third one are transformer-based systems, which is provided by organizers and described in session 2.

% The ResNet system is composed of three structures. The front-end CNN structure captures the high-level abstract patterns from local feature descriptors. Then, the global average pooling structure transforms the local feature maps into a fixed-dimensional utterance-level representation. Finally, a two fully-connected layer structure is used to classify the accents. More details about this system can be found in \cite{wu2019dku}.hich is provided by organizers and described in session 2.

\subsection{Experimental results}
\label{ssec:subhead}

Table 1 illustrates the accent recognition results of the baseline system and ours. From it, we can have the following observations. (1) E1 and E2 are trained under the traditional classification method. ResNet-based E1 system has a better result than E2. With ASR-initialization, E3 significantly enhances the performance, which indicates the strong correlation between the accent and the speech content. (2) E4 and E5 refer to the systems inserting accent labels to the beginning and the end of the transcripts. We find that our system adding tags at the beginning of their transcripts has a slightly better result. Decoding at the first time step achieves better performance and requires less computation. (3) Our E4 system outperforms the baseline E3 system, obtaining absolute improvements of 7.49\% on the test set 4.88\% on the development set, respectively. The phenomenon shows that joint training of accent recognition and speech recognition is a more effective approach. Our approach can better learn content information than the baseline system.

Table 2 compares the accuracy of our proposed method E4 and E3 in each accent category. We can see that our method outperforms E3 in all accent categories. For British, Indian, Korean, and Portugal accent English speech, our system achieves satisfying results. While for the utterances of Chinese, Japanese, American, and Russian accents, there is still a lot of room for improvement. 

We also implement the evaluation of our model on the accented speech recognition task (track two). The baseline system E6 is a transformer-based model decoding with an RNNLM \cite{data}. We removed the accent labels of the network outputs to calculate the word error rate (WER). Table 3 illustrates that E4 has an absolute improvement of 1.42\% and 2.39\% on the development set and test set over the baseline, respectively. The E4 is only used in track one because there are utterances of unseen accents in the test set of track two.

 \begin{table}
     \centering
     % \begin{tabular}{@{}lcccc@{}}
     \caption{WER (\%) of our method and baseline system on development set and test set of track two.}
      \vspace{0.2cm}
     \begin{adjustbox}{max width=0.99 \columnwidth}
         \begin{tabular}{c c c c c c}
             \toprule
             & Exp. & Method & Devel & Test \\ \midrule
             & E4 & \textbf{Our method-1}  & \textbf{5.5} & \textbf{5.9}   \\
             & E6 & \tabincell{c}{Transformer based ASR \\ + 0.3RNNLM \cite{data}}  & 6.92 & 8.29   \\
             % & E6 & \tabincell{c}{Our method-1*}  & 4.6 & 5.4   \\
             \bottomrule
         \end{tabular}
     \end{adjustbox}
    % \vspace{-0.5cm}
     \label{tab_snr}
    \vspace{-0.5cm}
 \end{table}
 
%  \begin{table}
%      \centering
%      % \begin{tabular}{@{}lcccc@{}}
%      \caption{Track 2: WER (\%) of our method in test set of correct accent and test set of wrong accent}
%       \vspace{0.2cm}
%      \begin{adjustbox}{max width=0.99 \columnwidth}
%          \begin{tabular}{c c c c c c}
%              \toprule
%              & Exp. & Method & Test-correct & Test-wrong & Test\\ \midrule
%              & E6 & \tabincell{c}{Our method-1}  & 5.3 & 6.9 & 5.9  \\
%              & E6 & \textbf{Our method-1*}  & \textbf{5.0} & \textbf{6.1} & \textbf{5.4}  \\
%              \bottomrule
%          \end{tabular}
%      \end{adjustbox}
%     \vspace{-0.5cm}
%      \label{tab_snr}
%     %  \vspace{-0.5cm}
%  \end{table}

\section{CONCLUSION}
\label{sec:majhead}

In this work, we present our submitted accent recognition system of AESRC2020. Our system is built upon a transformer-based end-to-end speech recognition system. First, we train the model in the pipeline of ASR. Then, we regenerate the output token list by adding accent labels and finetune our network parameter for the accent recognition task. The approach manages to help the model learn from both the accent labels and content information. Experimental results prove the effectiveness of our approach. In the future, we can also incorporate the gender or speaker information into the network training using this method.

% Below is an example of how to insert images. Delete the ``\vspace'' line,
% uncomment the preceding line ``\centerline...'' and replace ``imageX.ps''
% with a suitable PostScript file name.
% -------------------------------------------------------------------------
% \begin{figure}[htb]

% \begin{minipage}[b]{1.0\linewidth}
%   \centering
%   \centerline{\includegraphics[width=8.5cm]{imagE2}}
% %  \vspace{2.0cm}
%   \centerline{(a) Result 1}\medskip
% \end{minipage}
% %
% \begin{minipage}[b]{.48\linewidth}
%   \centering
%   \centerline{\includegraphics[width=4.0cm]{imagE4}}
% %  \vspace{1.5cm}
%   \centerline{(b) Results 3}\medskip
% \end{minipage}
% \hfill
% \begin{minipage}[b]{0.48\linewidth}
%   \centering
%   \centerline{\includegraphics[width=4.0cm]{imagE5}}
% %  \vspace{1.5cm}
%   \centerline{(c) Result 4}\medskip
% \end{minipage}
% %
% \caption{Example of placing a figure with experimental results.}
% \label{fig:res}
% %
% \end{figure}

%\vfill
%\pagebreak

\vfill\pagebreak

\bibliographystyle{IEEEbib}
\bibliography{strings,refs}

\end{document}